\documentclass[10pt,letterpaper]{article}
\usepackage{spconf,amsmath,graphicx}
\usepackage{booktabs}
\usepackage{array}
\usepackage{tabularx}
\usepackage{multirow}
\usepackage{enumitem}
\usepackage{amssymb}
\usepackage{url}
\title{RoomSFX: Compositional Video-to-Audio Generation with
Vision-Grounded Room Impulse Responses and Editable Stems}

\name{Hyeonwoo Park$^{1}$ and Hong Kook Kim$^{1,2,3}$%
\thanks{\small This work was partly supported by the Artificial Intelligence
Industrial Convergence Cluster Development Project funded by the MSIT, Korea
and Gwangju Metropolitan City.}}
\address{$^{1}$Dept.\ of AI and $^{2}$Dept.\ of EECS, Gwangju Institute of Science and Technology,\\ Gwangju 61005, Korea\quad
$^{3}$AunionAI Co., Ltd., Gwangju 61005, Korea}

\begin{document}
\maketitle

\begin{abstract}
Most video-to-audio (V2A) systems mix sources and room acoustics into
a single waveform, preventing independent edits. Compositional systems
separate sources but leave generation coupled or room acoustics
unmodeled. We propose RoomSFX, a training-free compositional V2A system
with sound event and acoustic space descriptors as the encoder--decoder
interface. A vision--language model groups shots by space and provides
four symbolic acoustic attributes. These are mapped to reverberation
time, direct-to-reverberant ratio, and band ratio to retrieve a room
impulse response (RIR) from six public RIR databases. Each source is generated
separately, rendered binaurally, and convolved with its space's RIR,
keeping sources and acoustics editable. On FoleyBench, RoomSFX achieves
the best FD-VGG of 2.076 among the compared systems. On FoleyBench-2S, which is constructed to evaluate room response changes across two
spaces,
RoomSFX matches shots of the same space in 75.1\% of clips versus
42.2--59.2\% for the baselines.
\end{abstract}

\begin{keywords}
Video-to-audio generation, compositional audio generation, room impulse
response retrieval, binaural rendering, vision-language models
\end{keywords}

\section{Introduction}
\label{sec:intro}

Video-to-audio (V2A) generation now produces convincing soundtracks that are
semantically and temporally aligned with silent
video~\cite{mmaudio,foleycrafter}.
However, monolithic models such as MMAudio~\cite{mmaudio} and
FoleyCrafter~\cite{foleycrafter} mix all sources into a single waveform,
making individual sounds difficult to remove or localize after
generation.
Step-by-step V2A synthesis via negative audio guidance
(NAG)~\cite{sonynag} generates one track per event, but each track
is negatively guided by the mixture of preceding tracks.
Therefore, the tracks are not generated independently and remain
monaural.

Our earlier VisionSFX~\cite{visionsfx} instead uses a
vision--language model (VLM) to identify sound sources and generates
a separate track for each, facilitating independent edits with virtually
no mutual dependency.
However, it spatializes sources using screen-relative visual cues
without modeling how the room changes their sound.
Bridging this gap requires estimating the acoustic properties of
the depicted scene.

In this paper, we propose RoomSFX, a training-free compositional V2A
system that localizes each sound event in the acoustic space of the depicted scene.
RoomSFX consists of an encoder and a decoder.
The encoder reads the video, decomposes it into a group of shots according to the acoustic space, and
produces two kinds of descriptors.
The first is a \emph{sound event descriptor}, one per sound source,
which describes what the source sounds like and where it is located.
The second is an \emph{acoustic space descriptor}, one per space,
which describes how the space renders the sound, such as reverberation.
The decoder of RoomSFX then has one renderer for each descriptor.
The event renderer synthesizes each source track, and the space
renderer applies the corresponding room response.
The source tracks and room acoustics are stored independently to be editable
after generation.

We evaluate RoomSFX against monolithic, multi-track, and spatialized
baselines on FoleyBench~\cite{foleybench}, which consists of 5,000
Foley-style clips with causal on-screen sources. Because the intrinsic acoustic properties within each clip in FoleyBench remain unchanged,
we also build FoleyBench-2S, where a pair of clips in FoleyBench are interleaved by cutting them in half, to test room response changes across
two spaces. Performance is evaluated in terms of audio quality, audio--visual alignment, room
consistency, and subjective listening.

The main contributions of this work are as follows.
\begin{itemize}[leftmargin=*, itemsep=2pt, parsep=0pt, topsep=3pt, partopsep=0pt]
  \item First, we define sound event and acoustic space descriptors
  as the interface between the encoder and decoder, making sources and room acoustics editable after generation.

  \item We then build a vision-grounded room response estimation pipeline that maps four  symbolic attributes of a
  space from VLM to reverberation time (RT$_{60}$),
  direct-to-reverberant ratio (DRR), and a band ratio
  to retrieve a room impulse response (RIR) from a corpus of
  98,833 responses without any training.

  \item Finally, we propose RoomSFX and validate it on FoleyBench,
  achieving the best FD-VGG of 2.076 among the compared
  systems.
  On FoleyBench-2S, RoomSFX matches shots of the same acoustic
  space in 75.1\% of clips, compared with 42.2--59.2\% for
  the baselines.

\end{itemize}

\section{Proposed RoomSFX for Editable and Room-Rendered V2A Generation}
\label{sec:method}

\begin{figure}
    \centering
    \includegraphics[width=1\linewidth]{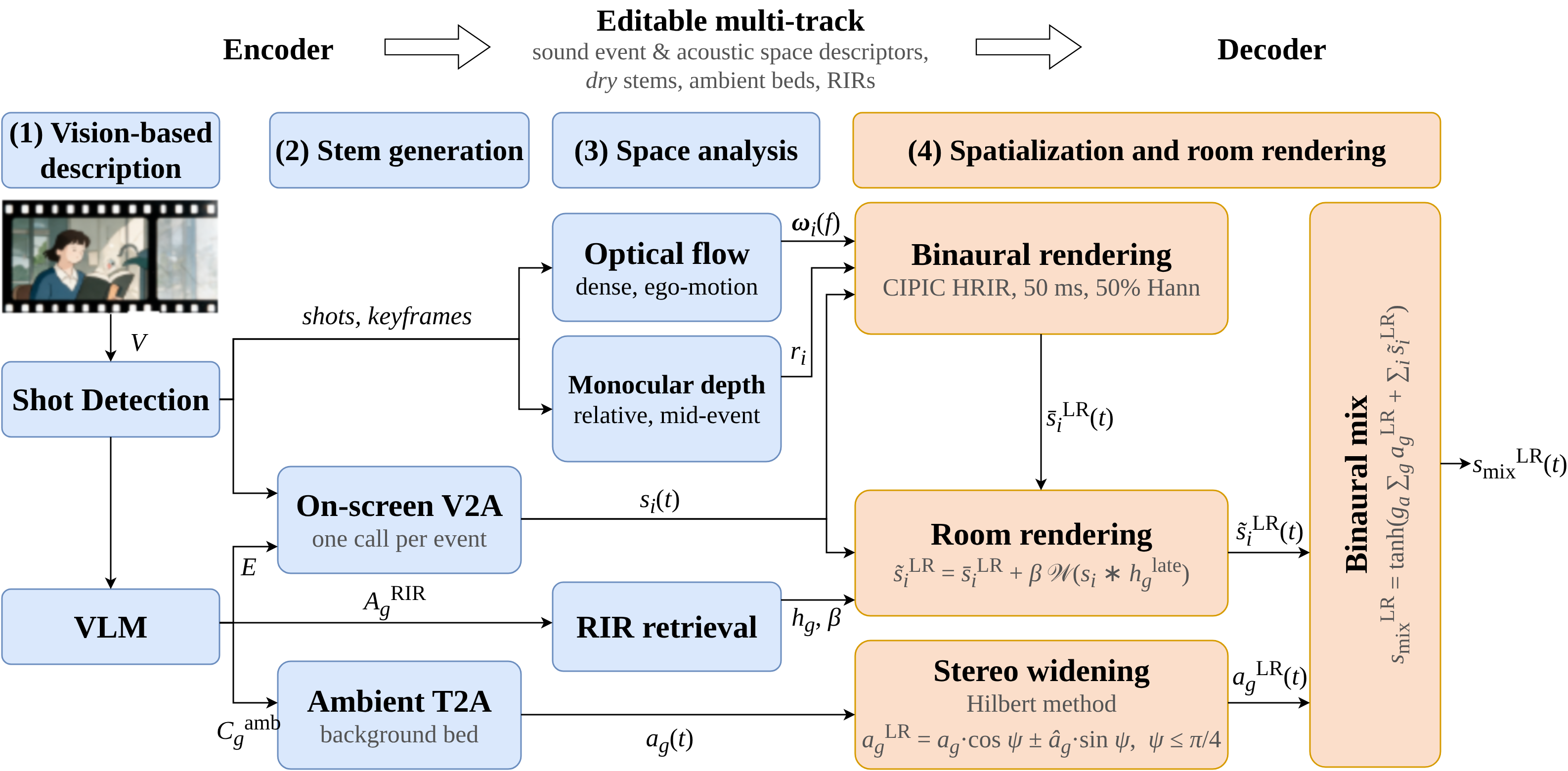}
  \vspace{-0.8cm}
  \caption{The proposed RoomSFX pipeline.}
  \label{fig:overview}
  \vspace{-0.5cm}
\end{figure}

Fig.~\ref{fig:overview} presents the V2A pipeline of the proposed RoomSFX.
Given a silent clip $V$, shots and keyframes are detected and grouped space-wise by a VLM,
yielding an event list $E=\{(t_i^{\mathrm{on}}, t_i^{\mathrm{off}}, p_i)\}_{i=1}^{N_E}$ and,
for each shot group $g$, an ambient caption $C_g^{\mathrm{amb}}$ and acoustic attributes $A_g^{\mathrm{RIR}}$.
Each event sound $s_i(t)$ and ambient audio $a_g(t)$ are generated by a V2A and a text-to-audio (T2A) model, respectively.
The space analysis stage estimates the on-screen trajectory $\boldsymbol{\omega}_i(f)$ and mid-event distance $r_i$ of each event
and retrieves an RIR $h_g(t)$ from $A_g^{\mathrm{RIR}}$; these parameters constitute the two descriptors listed with their associated audio tracks in Table~\ref{tab:desc}.
Finally, $s_i(t)$ is rendered binaurally and reverberated with $h_{g}(t)$ into $\tilde{s}_i^{\mathrm{LR}}(t)$, and
$a_g(t)$ is widened into stereo $a_g^{\mathrm{LR}}(t)$. All tracks are then stored as an editable multi-track
and mixed into the final output $s_{\mathrm{mix}}^{\mathrm{LR}}(t)$. Each stage is described as follows.

\subsection{Vision analysis and sound generation}
\label{ssec:desc}

\subsubsection{Vision-based description for audio generation}

As shown in Fig.~\ref{fig:overview}, the first stage of RoomSFX decomposes a video clip into a sequence of shots using TransNetV2~\cite{transnet}.
Next, a VLM, implemented by Gemma 4 (31B)~\cite{gemma4} with temperature 0, clusters the shots into different space groups. Note that the VLM dynamically decides the total number of groups, $N_G$.
Each group corresponds to a physical space in which the sound events share ambient and room acoustics.

Subsequently, the VLM analyzes video clips belonging to each group to identify sound events. This generates a list of sound events, $E$, with
the onset, offset, and a prompt describing what the
source sounds like rather than looks like, denoted as $(t_i^{\mathrm{on}}, t_i^{\mathrm{off}}, p_i)$ for the $i$-th sound event. Here, we provide the VLM a prompt indicating that a one-source, one-event
rule keeps a continuous sound, such as rain, as one long event
and short repeated sounds, such as bounces, as separate events.
Simultaneously, the VLM is controlled to provide an ambient caption, $C_g^{\mathrm{amb}}$, and the acoustic attributes of the space, $A_g^{\mathrm{RIR}}$, for the $g$-th group.

\begin{table}[t]
\setlength{\tabcolsep}{1pt}
\centering
\caption{Fields of the two descriptors and their associated audio tracks. V: written by the VLM; D: derived in the RoomSFX pipeline.}
\label{tab:desc}
\small
\begin{tabularx}{\columnwidth}{@{}>{\raggedright\arraybackslash}p{1.9cm}%
l@{\hspace{2pt}}c%
>{\raggedright\arraybackslash}X@{}}
\toprule
Descriptor & Field & Src. & Description \\
\midrule
Sound~event
 & $N_E$ & V & Number of sound events \\
 & $t_i^{\mathrm{on}}, t_i^{\mathrm{off}}, p_i$ & V & Onset, offset, and a prompt of what the source sounds like \\
 & $g(i)$ & D & Space group associated with event $i$ \\
 & $s_i(t)$ & D & Event sound generated by the V2A model before rendering \\
 & $\boldsymbol{\omega}_i(f), r_i$ & D & On-screen position at frame $f$, and mid-event distance \\
\midrule
Acoustic~space
 & $N_G$ & V & Number of space groups \\
 & $C_g^{\mathrm{amb}}$ & V & Ambient caption of the space \\
 & $A_g^{\mathrm{RIR}}$ & V & Four symbolic acoustic attributes used for RIR retrieval \\
 & $a_g(t)$ & D & Mono ambient audio generated by the T2A model\\
 & $h_g(t)$ & D & RIR retrieved from $A_g^{\mathrm{RIR}}$ by Eq.~(\ref{eq:nn}) \\
\bottomrule
\end{tabularx}
\vspace{-0.5cm}
\end{table}

\subsubsection{Event and ambient sound stem generation}
\label{ssec:gen}
Based on the event description ($p_i$), the $i$-th event sound stem, $s_i(t)$, is generated by an on-screen V2A model (MMAudio)~\cite{mmaudio}, over the interval
$[t_i^{\mathrm{on}}, t_i^{\mathrm{off}}]$ plus a 0.8\,s decay tail shaped
by a raised-cosine fade.
Each event invokes its own generation call and thus can land at an explicit and editable position.

Monaural ambient audio, $a_g(t)$, is generated once for each group by applying $C_g^{\mathrm{amb}}$ to an ambient T2A model (TangoFlux~\cite{tangoflux}), and it is only widened to stereo at rendering time. As the video transitions to a different space,
the ambient audio tracks of the two spaces are joined by an equal-power crossfade
of 0.15\,s at a hard cut and 0.8\,s at a dissolve.

\subsection{Space analysis}
\label{ssec:spat}

The space analysis stage estimates the on-screen trajectory and mid-event distance of
each sound event, $(\boldsymbol{\omega}_i, r_i)$, and retrieves an RIR for each group, $h_g(t)$,
from the input video clip and the acoustic attributes $A_g^{\mathrm{RIR}}$, respectively.

First, we estimate the trajectory of a sound event from the video using the dense optical flow~\cite{farneback} with ego-motion subtracted by the
frame-wise median. In other words, we have the following flow-weighted centroid:
\begingroup
\small
\begin{equation}
  \boldsymbol{\omega}_i(f)=
  \frac{\sum_{(x,y)\in\Omega_i}\|\tilde{F}(x,y,f)\|\,(x,y)^{\top}}
       {\sum_{(x,y)\in\Omega_i}\|\tilde{F}(x,y,f)\|}.
  \label{eq:centroid}
\end{equation}
\endgroup
\noindent Here, $f$ denotes the frame index,
$(x,y)$ is a pixel coordinate on the screen,
$\Omega_i$ is the set of pixels inside the region of event $i$, and
$\tilde{F}(x,y,f)\in\mathbb{R}^{2}$ denotes the dense optical flow vector at pixel $(x,y)$ of frame $f$
after ego-motion compensation.
In addition, $\|\tilde{F}(x,y,f)\|$ is its magnitude,
and $\boldsymbol{\omega}_i(f)\in\mathbb{R}^{2}$ is the resulting on-screen position of event $i$ at frame $f$,
computed as the motion-weighted centroid of $\Omega_i$. The centroid, $\boldsymbol{\omega}_i(f)$, is exponentially
smoothed over frames, holding its previous value on frames whose total
flow falls below a threshold. Then, the coordinate of $\boldsymbol{\omega}_i(f)$ is mapped linearly to a
screen-relative azimuth $\theta_i(f) \in [-80^{\circ}, 80^{\circ}]$ and
elevation $\phi_i(f) \in [-45^{\circ}, 45^{\circ}]$; no camera intrinsics
are used.

Second, to estimate a mid-event distance, a mid-event depth map~\cite{depth} is min-max normalized to $[0, 1]$, and sampling it at the mid-event centroid yields the range $r_i (\leq 1)$, which sets the distance gain $g_i = 1 - \alpha r_i$ with $\alpha = 0.7$, hence $g_i\in [0.3, 1]$.

\begin{figure}
    \centering
    \includegraphics[width=1\linewidth]{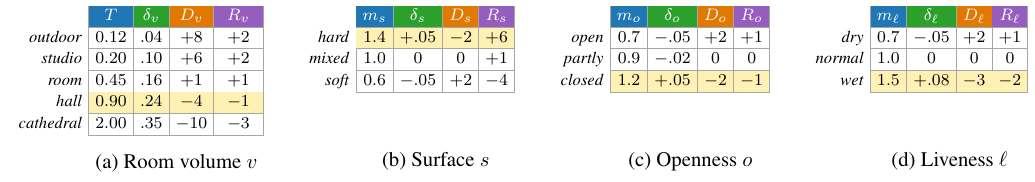}
    \vspace{-0.8cm}
    \caption{Score assignments for the four acoustic attributes. Shaded rows mark the example in the text.}
    \label{fig:scoring}
    \vspace{-0.5cm}
\end{figure}

The acoustic space of each group is represented by an RIR, $h_g(t)$, characterized by an RT$_{60}$~\cite{schroeder}, a DRR~\cite{zahorik}, and a band ratio $\rho$, together with a wet level $\beta$.
To this end, we first assign scores to each element of
$A_g^{\mathrm{RIR}}=(v,s,o,\ell)$, i.e., room volume, surface, openness, and liveness, as shown in Fig.~\ref{fig:scoring}. Then, we calculate the estimates of RT$_{60}$, DRR, $\rho$,
and $\beta$ corresponding to $A_g^{\mathrm{RIR}}$ as follows:
\begingroup
\small
\setlength{\abovedisplayskip}{4pt plus 1pt minus 1pt}
\setlength{\belowdisplayskip}{4pt plus 1pt minus 1pt}
\setlength{\jot}{1pt}
\begin{align}
\widehat{\mathrm{RT}}_{60} &= T(v)m_s(s)m_o(o)m_\ell(\ell), \label{eq:rt60}\\
\widehat{\mathrm{DRR}} &= D_v(v)+D_s(s)+D_o(o)+D_\ell(\ell)\in[-20,15], \label{eq:drr}\\
\hat{\rho} &= R_v(v)+R_s(s)+R_o(o)+R_\ell(\ell)\in[-12,12], \label{eq:rho}\\
\hat{\beta} &= \delta_v(v)+\delta_s(s)+\delta_o(o)+\delta_\ell(\ell)\in[0.02,0.45]. \label{eq:beta}
\end{align}
\endgroup
Here, $T(\cdot)$, $m_{(\cdot)}$, $\delta_{(\cdot)}$, $D_{(\cdot)}$, and $R_{(\cdot)}$ denote the scores in Fig.~\ref{fig:scoring}.
RT$_{60}$ is composed multiplicatively so that each attribute scales the base
decay time, $T(v)$, given by the enclosure and size, whereas DRR, $\rho$ (in dB), and
$\beta$ are additive offsets. For example,
$A_g^{\mathrm{RIR}}=(\text{hall},\text{hard},\text{closed},\text{wet})$
yields $\widehat{\mathrm{RT}}_{60}=0.90\times1.4\times1.2\times1.5\approx2.27$~s,
$\widehat{\mathrm{DRR}}=-4-2-2-3=-11$~dB,
$\hat\rho=-1+6-1-2=2$~dB, and
$\hat\beta=0.24+0.05+0.05+0.08=0.42$.

Next, using $(\widehat{\mathrm{RT}}_{60},\widehat{\mathrm{DRR}},\hat\rho)$, the
nearest RIR is retrieved from a corpus
$\mathcal{C}=\{(h_j,\tau_j,d_j,\rho_j)\}_{j=1}^{N}$ with $N=98{,}833$ responses from six public datasets:
OpenSLR-28~\cite{rirsnoises}, ARNI~\cite{arni},
dEchorate~\cite{dechorate}, MIT IR Survey~\cite{mitir},
EchoThief~\cite{echothief}, and ACE Challenge~\cite{ace}.
Here, $\tau_j$,
$d_j$, and $\rho_j$ are the RT$_{60}$, DRR, and band ratio of $h_j$. Thus, the RIR corresponding to the estimates of $(\widehat{\mathrm{RT}}_{60},\widehat{\mathrm{DRR}},\hat\rho)$
is found as $h_g(t)=h_{j^\star}(t)$  by
\begingroup
\small
\begin{equation}
j^\star = \arg\min_j \Bigl[\bigl|\log(\tau_j/\widehat{\mathrm{RT}}_{60})\bigr|
 + w_d\bigl|d_j-\widehat{\mathrm{DRR}}\bigr|
 + w_\rho\bigl|\rho_j-\hat\rho\bigr|\Bigr],
\label{eq:nn}
\end{equation}
\endgroup
where $w_d=0.05$ and $w_\rho=0.1$ were determined by exhaustive search. In (\ref{eq:nn}), a log-reverberation-time distance, which penalizes a relative error in
decay time equally regardless of its absolute scale, is refined by the DRR and
band-ratio terms.

The parameters obtained in Sections~\ref{ssec:desc} and~\ref{ssec:spat} are organized in the sound event descriptor and acoustic space descriptor, which are transferred to the decoder of RoomSFX.

\begin{table*}[!t]
\centering
\caption{Performance comparison of audio quality and A--V alignment between the proposed RoomSFX and baselines on FoleyBench ($N_G{=}1$), and room consistency on  FoleyBench-2S ($N_G{=}2$).
Bold marks the best value in
each dataset and column.}
\label{tab:results}
\small
\setlength{\tabcolsep}{2pt}
\begin{tabular}{@{}l@{\hspace{6pt}}lcccccccccc@{}}
\toprule
 & & \multicolumn{5}{c}{Audio quality} & \multicolumn{2}{c}{A--V alignment} & \multicolumn{3}{c}{Room consistency ($N_G{=}2$)} \\
\cmidrule(lr){3-7}\cmidrule(lr){8-9}\cmidrule(l){10-12}
Type & Method & FD$_{\mathrm{VGG}}\!\downarrow$ & FD$_{\mathrm{PANNs}}\!\downarrow$ & KL$_{\mathrm{PANNs}}\!\downarrow$ & KL$_{\mathrm{PaSST}}\!\downarrow$ & IS$\uparrow$ & IB$\uparrow$ & DeSync$\downarrow$ & $d_{\mathrm{AA}}\!\downarrow$ & $d_{\mathrm{AB}}\!\uparrow$ & acc.$\uparrow$ \\
\midrule
\multirow{2}{*}{\textit{Monolithic}}
 & MMAudio~\cite{mmaudio} & 2.157 & 9.57 & 2.738 & 2.459 & \textbf{10.16} & \textbf{0.313} & 0.452 & 5.00 & 4.80 & 0.422 \\
 & Hunyuan-Foley~\cite{hunyuanfoley} & 3.152 & 19.13 & 3.148 & 2.708 & 4.59 & 0.310 & 0.525 & 4.70 & 5.40 & 0.565 \\
\addlinespace[3pt]
\multirow{3}{*}{\textit{Multi-track}}
 & NAG~\cite{sonynag} & 3.107 & 16.53 & 2.836 & 2.175 & 4.93 & 0.253 & \textbf{0.443} & 4.28 & 4.23 & 0.449 \\
 & VisionSFX~\cite{visionsfx} & 2.517 & 9.35 & \textbf{2.437} & \textbf{1.932} & 6.55 & 0.255 & 0.550 & 3.88 & 4.68 & 0.592 \\
 & \textbf{RoomSFX (ours)} & \textbf{2.076} & \textbf{9.30} & 2.451 & \textbf{1.932} & 6.25 & 0.260 & 0.568 & \textbf{3.83} & \textbf{5.80} & \textbf{0.751} \\
\bottomrule
\end{tabular}
\vspace{-0.5cm}
\end{table*}

\subsection{Spatialization and room rendering}
\label{ssec:room}

This stage renders event sounds and ambient audio from the aforementioned descriptors. Specifically, the binaural renderer first renders each event sound, $s_i(t)$, using $\boldsymbol{\omega}_i(f)$ and $r_i$, where the frame index $f$ is converted to time using the video frame rate. In other words, a head-related transfer function (HRTF) is obtained at every frame from the CIPIC dataset~\cite{cipic} to implement a moving source. We compute its azimuth and elevation using $\boldsymbol{\omega}_i(f)$, and set its scaling with the distance gain $g_i$, resulting in a stereo time-domain response, $\mathrm{HRTF}_i^{\mathrm{LR}}(t)$. We thus have a stereo stem audio, $\bar{s}_i^{\mathrm{LR}}(t)=s_i(t)*\mathrm{HRTF}_i^{\mathrm{LR}}(t)$, where $*$ denotes convolution. Subsequently, the room renderer adds the late reverberation of its space as $\tilde{s}_i^{\mathrm{LR}}(t)=\bar{s}_i^{\mathrm{LR}}(t)+\hat\beta\,\mathcal{W}\{s_i(t)*h_g^{\mathrm{late}}(t)\}$, where $h_g^{\mathrm{late}}(t)$ is $h_g(t)$ with the first 50\,ms after its direct peak removed and normalized to unit energy, $\hat\beta$ is the wet level in Eq.~(\ref{eq:beta}), and $\mathcal{W}\{\cdot\}$ is the Hilbert stereo widening described below.

In parallel, the monaural ambient audio, $a_g(t)$, is expanded into stereo by a stereo widening process,
which yields $a_g^{\mathrm{LR}}(t)$ to provide a sense of spatial extent.
In particular, $a_g^{\mathrm{LR}}(t)=\mathcal{W}\{a_g(t)\}$ is represented as $a_g(t)\cos\psi \pm
\hat{a}_g(t)\sin\psi$, where $\hat{a}_g(t)$ is the Hilbert transform of $a_g(t)$ with
$\psi \leq \pi/4$~\cite{hilbert}; we use $\psi = 0.9\pi/4$. Stereo channels share equal
magnitude spectra, so $a_g^{\mathrm{LR}}(t)$ carries no interaural level difference.

All rendered signals, $\tilde{s}_i^{\mathrm{LR}}(t)$ and $a_g^{\mathrm{LR}}(t)$, are stored as a multi-track for editability,
and they are mixed into the final output $s_{\mathrm{mix}}^{\mathrm{LR}}(t)$ by summing the tracks and applying a $\tanh$ limiter as follows:
\begin{equation}
  s_{\mathrm{mix}}^{\mathrm{LR}}(t) = \tanh\!\left(g_a\sum_{g =1}^{N_G} a_g^{\mathrm{LR}}(t)
                 + \sum_{i=1}^{N_E} \tilde{s}_i^{\mathrm{LR}}(t)\right),
  \label{eq:mix}
\end{equation}
where $g_a$ is a scaling factor of ambient audio against event sound, and we experimentally set it to 0.15. Note that $a_g^{\mathrm{LR}}(t)$ is placed during shots belonging to the $g$-th group, with crossfades between spaces as described earlier. Removing or replacing one sound event therefore requires only
re-mixing the stored tracks, without regenerating the others.

\section{Experiments}
\label{sec:exp}

\subsection{Setup}
\label{ssec:setup}

RoomSFX was evaluated on FoleyBench~\cite{foleybench}, which contains
5,000 Foley-style clips with on-screen sound sources and one acoustic
space per clip. We also built FoleyBench-2S ($N_G=2$) by interleaving
the halves of two clips into an A($\mathrm{shot}_1$)--B($\mathrm{shot}_2$)--A($\mathrm{shot}_3$)--B($\mathrm{shot}_4$) sequence, yielding an additional 5,000
clips for evaluating space changes and revisits.

We compared RoomSFX against two monolithic systems,
MMAudio~\cite{mmaudio} and Hunyuan-Foley~\cite{hunyuanfoley},
and two multi-track systems, NAG~\cite{sonynag} and
VisionSFX~\cite{visionsfx}.
We implemented NAG following the procedure in~\cite{sonynag}.
Each baseline was provided with the full clip as a single input, and no system was given a ground-truth space map. Thus, RoomSFX estimated the space groups and their acoustic attributes from the video.

We evaluated generation quality by Fr\'echet distance (FD) on
VGGish~\cite{vggish} and PANNs~\cite{panns} embeddings, KL divergence
on PANNs and PaSST~\cite{passt} class posteriors, and the inception
score (IS)~\cite{is} on PANNs posteriors.
We measured the audio--visual alignment using the ImageBind audio--video
cosine similarity (IB-score)~\cite{imagebind} and
DeSync~\cite{mmaudio}, the Synchformer~\cite{synchformer} offset
averaged over the first and last 4.8\,s segments.
For these metrics, outputs were truncated to 7.9\,s, downmixed to
mono when stereo, and loudness-normalized to $-30.89$\,LUFS.

To measure the room consistency, a 1,024-point short-time Fourier transform (STFT) was applied to the audio of each shot with a shift of 256 samples, and 30 log-spaced bands
over 50--8000\,Hz were pooled over all the audio frames.
The resulting 30-dimensional vector is the fingerprint of the shot.
In this work, a room-aware spectral distance (RASD) was defined by the mean absolute difference between the fingerprints of two shots in dB.
Specifically, we report $d_{\mathrm{AA}}=\mathrm{RASD}(\mathrm{shot}_1,\mathrm{shot}_3)$
for the same space and
$d_{\mathrm{AB}}=\mathrm{RASD}(\mathrm{shot}_1,\mathrm{shot}_2)$
for different spaces.

Finally, a listening test compared RoomSFX with MMAudio+RIR and NAG+RIR, the
baseline outputs convolved with the RIR retrieved by RoomSFX.
Eleven participants rated the loudness-matched outputs over headphones, in
random order without labels, on a five-point mean opinion score (MOS) scale
for agreement with the video, spatial impression (position, distance, and
reverberation), and realism.

\subsection{Results and discussion}
\label{ssec:gen-results}

Table~\ref{tab:results} compares the proposed RoomSFX with the monolithic and multi-track
baselines on FoleyBench and Foley\-Bench-2S.\footnote{Audio samples are available at
\url{https://roomsfx.aunionai.ai}.}
For audio quality, RoomSFX achieved the lowest FD$_{\mathrm{VGG}}$ (2.076) and
FD$_{\mathrm{PANNs}}$ (9.30) and tied with VisionSFX for the lowest
KL$_{\mathrm{PaSST}}$ (1.932).
VisionSFX obtained a slightly lower KL$_{\mathrm{PANNs}}$ (2.437 versus 2.451).
MMAudio obtained the highest IS (10.16 versus 6.25 for RoomSFX).
This was because IS rewarded audio that a classifier assigned to a single class, whereas RoomSFX
mixed several event tracks with an ambient track and a room response.

For A--V alignment, MMAudio obtained the highest IB (0.313), whereas the IB
values of the three multi-track systems all lay between 0.253 and 0.260.
This was also because IB compared one embedding of the whole video with one embedding of the audio,
which favored a single track generated from the whole clip over a mix of
separately generated sources.
For DeSync, NAG and MMAudio obtained the lowest values (0.443 and 0.452).
VisionSFX and RoomSFX obtained 0.550 and 0.568, which we attributed to their
event intervals being estimated by the VLM.
The room rendering accounted for little of this gap (0.568 versus 0.550).

For room consistency, RoomSFX obtained the highest accuracy of 0.751,
compared with 0.422--0.592 for the baselines.
Its margin between $d_{\mathrm{AB}}$ and $d_{\mathrm{AA}}$ was 1.97\,dB (5.80 versus 3.83\,dB),
while the margin of every baseline was at most 0.80\,dB.
RoomSFX assigns one RIR and one ambient track to each space group, whereas
the baselines have no representation of the space.

For the listening test, RoomSFX obtained the highest MOS of 3.52, compared
with 2.87 for MMAudio+RIR and 2.29 for NAG+RIR.
All three systems used the same RIR, but only RoomSFX places each source at
its on-screen position and distance, which the listeners were asked to judge.

\section{Conclusion}
\label{sec:conclusion}
In this paper, we proposed RoomSFX, a training-free compositional V2A
system that keeps the sources and acoustics of a scene editable
by defining a pair of scene descriptors that serve as the
interface between the encoder and the decoder. A VLM provided four symbolic
attributes per space for each video, which were then mapped to RT$_{60}$, DRR, and a band
ratio to retrieve an RIR from 98,833 responses collected from six public RIR databases. On FoleyBench, RoomSFX
achieved the best FD-VGG among all compared systems. On FoleyBench-2S, it
matched shots of the same space in 75.1\% of clips against
42.2--59.2\% for the baselines. A limitation is the hand-designed attribute-to-RIR
mapping.  Future work will address this limitation through data-driven estimation.

\section{Compliance with Ethical Standards}
The listening test with eleven consenting volunteers collected no personal
data and required no ethical approval under institutional policy; all other
data were public.


\begin{thebibliography}{99}
\setlength{\itemsep}{1pt}\setlength{\parskip}{1pt}
\bibitem{mmaudio} H.~K.~Cheng et~al., ``MMAudio: Taming multimodal joint
training for high-quality video-to-audio synthesis,'' in \emph{Proc. CVPR}, 2025, pp.~28901--28911.

\bibitem{foleycrafter} Y.~Zhang et~al., ``FoleyCrafter: Bring silent videos to life
with lifelike and synchronized sounds,'' \emph{Int. J. Comput. Vis.},
vol.~134, no.~1, Art.~no.~46, 2026.

\bibitem{sonynag} A.~Hayakawa et~al.,
``Step-by-step video-to-audio synthesis via negative audio guidance,''
in \emph{Proc. ECCV}, ser. LNCS, vol.~17006, 2026, pp.~681--698.

\bibitem{visionsfx} H.~Park et~al., ``Listening to motion in space:
Vision-grounded event-wise video-to-audio generation and rendering,''
in \emph{Proc. Interspeech (Show \& Tell)}, 2026, to appear.

\bibitem{foleybench} S.~Dixit et~al.,
``FoleyBench: A benchmark for video-to-audio models,''
in \emph{Proc. ICASSP}, 2026, pp.~14512--14516.

\bibitem{transnet} T.~Sou\v{c}ek et~al., ``TransNet V2: An effective
deep network architecture for fast shot transition detection,''
in \emph{Proc. 32nd ACM Int. Conf. Multimedia (MM)}, 2024, pp.~11218--11221.

\bibitem{gemma4} Gemma Team, ``Gemma 4 technical report,''
\emph{arXiv preprint arXiv:2607.02770}, 2026.

\bibitem{tangoflux} C.-Y.~Hung et~al., ``TangoFlux: Super fast and faithful text to
audio generation with flow matching and CLAP-ranked preference
optimization,'' in \emph{Proc. ICLR}, 2026.

\bibitem{farneback} G.~Farneb\"ack, ``Two-frame motion estimation based on
polynomial expansion,'' in \emph{Proc. SCIA}, 2003, pp.~363--370.

\bibitem{depth} L.~Yang et~al., ``Depth Anything V2,''
in \emph{Advances in Neural Information Processing Systems}, vol.~37,
2024, pp.~21875--21911.

\bibitem{schroeder} M.~R.~Schroeder, ``New method of measuring reverberation
time,'' \emph{J. Acoust. Soc. Am.}, vol.~37, no.~3, pp.~409--412, 1965.

\bibitem{zahorik} P.~Zahorik, ``Direct-to-reverberant energy ratio sensitivity,''
\emph{J. Acoust. Soc. Am.}, vol.~112, no.~5, pp.~2110--2117, 2002.

\bibitem{rirsnoises} T.~Ko et~al., ``A study on data augmentation of reverberant
speech for robust speech recognition,'' in \emph{Proc. ICASSP}, 2017,
pp.~5220--5224.

\bibitem{arni} K.~Prawda et~al.,
``Dataset of impulse responses from variable acoustics room Arni at
Aalto Acoustic Labs,'' Zenodo, 2022, doi: 10.5281/zenodo.6985104.

\bibitem{dechorate} D.~Di~Carlo et~al., ``dEchorate: A calibrated room
impulse response dataset for echo-aware signal processing,''
\emph{EURASIP J. Audio, Speech, Music Process.}, vol.~2021,
Art.~no.~39, 2021.

\bibitem{mitir} J.~Traer et~al., ``Statistics of natural
reverberation enable perceptual separation of sound and space,''
\emph{Proc. Natl. Acad. Sci. USA}, vol.~113, no.~48, pp.~E7856--E7865, 2016.

\bibitem{echothief} C.~Warren, ``EchoThief impulse response library,''
\url{https://www.echothief.com/}, accessed Sep.~15, 2026.

\bibitem{ace} J.~Eaton et~al.,
``The ACE challenge---Corpus description and performance evaluation,''
in \emph{Proc. IEEE WASPAA}, 2015, pp.~1--5.

\bibitem{hunyuanfoley} S.~Shan et~al., ``HunyuanVideo-Foley: Multimodal diffusion
with representation alignment for high-fidelity Foley audio generation,''
\emph{arXiv preprint arXiv:2508.16930}, 2025.

\bibitem{cipic} V.~R.~Algazi et~al.,
``The CIPIC HRTF database,'' in \emph{Proc. IEEE Workshop on Applications
of Signal Processing to Audio and Acoustics (WASPAA)}, 2001, pp.~99--102.

\bibitem{hilbert} J.~O.~Smith~III, \emph{Mathematics of the Discrete Fourier
Transform (DFT): With Audio Applications}, 2nd~ed.
W3K Publishing, 2007.

\bibitem{vggish} S.~Hershey et~al., ``CNN architectures for large-scale audio
classification,'' in \emph{Proc. ICASSP}, 2017, pp.~131--135.

\bibitem{panns} Q.~Kong et~al., ``PANNs: Large-scale pretrained audio neural
networks for audio pattern recognition,'' \emph{IEEE/ACM Trans. Audio,
Speech, Lang. Process.}, vol.~28, pp.~2880--2894, 2020.

\bibitem{passt} K.~Koutini et~al.,
``Efficient training of audio transformers with patchout,''
in \emph{Proc. Interspeech}, 2022, pp.~2753--2757.

\bibitem{is} T.~Salimans et~al., ``Improved techniques for training GANs,''
in \emph{Advances in Neural Information Processing Systems}, vol.~29,
2016, pp.~2234--2242.

\bibitem{imagebind} R.~Girdhar et~al., ``ImageBind: One embedding space to bind
them all,'' in \emph{Proc. CVPR}, 2023, pp.~15180--15190.

\bibitem{synchformer} V.~Iashin et~al.,
``Synchformer: Efficient synchronization from sparse cues,''
in \emph{Proc. ICASSP}, 2024, pp.~5325--5329.

\end{thebibliography}
\end{document}